# A continuous-wave polychromatic laser guide star in the mesosphere

M. Brekenfeld[1*], T. Ott[2*], C. Renkl[1], S. Hepp[1], M. Enderlein[1], A. Zach[1], T. Mayer[1], A. Amarotico[1], A. Niggebaum[1], T. Kasper[3], D. Lentrodt[1], P. Putzer[1], B. Dimke[1], G. Heinze[1], G. Bourdarot[2], H. Feuchtgruber[2], Q. Fournier[2], S. Rabien[2], S. Stevenson[2], W. Forth[3], F. Eisenhauer[2,4], F. Lison[1]

**Affiliations:**

[1]TOPTICA Projects GmbH, Lochhamer Schlag 19, 82166 Gräfelfing, Germany

[2]Max Planck Institute for Extraterrestrial Physics, Giessenbachstr. 1, 85748 Garching, Germany

[3]Allgäuer Volkssternwarte Ottobeuren e.V., Wolferts 40, 87724 Ottobeuren, Germany

[4]Technical University of Munich, TUM School of Natural Sciences, Physics Department, 85747 Garching, Germany

*Corresponding authors. Email: ott@mpe.mpg.de, manuel.brekenfeld@toptica-projects.com

**Abstract:** Laser guide stars enable all-sky adaptive optics, yet the requirement to measure tip/tilt on a natural guide star limits overall sky coverage. We report for the first time on the generation of a continuous-wave polychromatic laser guide star by illuminating the mesospheric sodium layer with coaligned lasers at 589 and 569 nm. The resulting artificial source was detected at 589, 569, and 330 nm. With laser powers of 60 and 40 W launched at the two excitation wavelengths, respectively, the measured photon returns were approximately $2 \times 10^7$, $3 \times 10^4$, and $3.5 \times 10^3$ photons/$m^2$/s. Parameter scans confirmed a quantum mechanical model. These measurements establish continuous-wave polychromatic sodium beacons as a potential basis for all-sky atmospheric tip–tilt sensing.

**Introduction:** Atmospheric turbulence limits the angular resolution of ground-based telescopes by distorting the phase of incoming light. Adaptive optics can compensate for these distortions, but only when a sufficiently bright reference source is located close to the scientific target. Natural guide stars (NGS) that meet this requirement are sparse, especially outside the galactic plane where most extragalactic scientific targets are found. Laser guide stars (LGS) create artificial reference light sources in the atmosphere and thereby enable high-order wavefront correction over a larger fraction of the sky (1–3).

A conventional monochromatic LGS cannot, however, be used to measure the tip and tilt aberration introduced by the atmosphere. Since atmospheric deflection affects both the outgoing laser beam and the light returning from the LGS equally, information about atmospheric tip-tilt is lost in the measurement of the artificial beacon (4, 5). Existing LGS adaptive-optics systems therefore obtain tip/tilt information from an additional NGS. The scarcity of sufficiently bright stars within the isokinetic field restricts sky coverage, again particularly at high galactic latitudes (6).

Several approaches have been proposed to recover tip/tilt from a laser beacon without a natural reference star. Auxiliary telescopes can observe the outgoing beam or the sodium beacon from a displaced direction, using the resulting parallax or perspective-dependent elongation to distinguish uplink motion from downlink tilt (14-16). Other methods exploit the finite propagation time between launch and detection: atmospheric turbulence evolves during the approximately 0.6-ms round trip to the sodium layer, leaving a small temporal signature from which absolute tilt can be inferred (17, 21, 22). These approaches avoid polychromatic excitation but require additional baselines, precise knowledge of the beacon geometry or sodium-layer profile, or measurement of a small time-dependent signal. A polychromatic laser guide star instead encodes the tilt in the simultaneous differential displacement of two wavelengths emitted from the same mesospheric volume.

The polychromatic laser guide star (pLGS) exploits the wavelength dependence of the refractive index of air (7). Light emitted at different wavelengths from the same atmospheric volume experiences different angular deflections as it propagates downward. The resulting differential displacement is proportional to the absolute atmospheric tilt and can therefore, in principle, be used to measure it. Sensitivity improves with spectral separation between beacon components and towards ultraviolet wavelengths, due to increased atmospheric dispersion.

A promising approach uses resonant two-color excitation of mesospheric sodium. Laser radiation at 589 and 569 nm drives sodium atoms from the $3S_{1/2}$ ground state through $3P_{3/2}$ to $4D_{5/2}$ (see Fig. 1). Radiative decay from the upper state produces multiple emission lines with wavelengths extending from 330 nm to approximately 2.3 μm originating from the same mesospheric sodium volume.

Earlier pulsed-laser experiments demonstrated the physical and photometric feasibility of this approach. The PASS experiment detected 330-nm and 589-nm cascade emissions following two-color excitation of mesospheric sodium, and PASS-2 reported photometry at 330, 569, 589 nm (8, 9). These experiments used spectrally broadened, nanosecond laser pulses with average powers of hundreds of watts. Detector sensitivity and the absence of a suitable common-path astrometric system precluded direct atmospheric tip–tilt retrieval. Subsequent studies modelled the sodium return and expected adaptive-optics performance (10–12), but an implementation based on compact, narrow-linewidth continuous-wave lasers had not been demonstrated on sky.

Here, we report the generation and quantitative characterization of a continuous-wave pLGS in the mesospheric sodium layer. We detected emission at 589, 569, and 330 nm, confirmed its dependence on the two excitation fields, and compared the measured return with a hyperfine- and Zeeman-resolved quantum-dynamical model. The experiment establishes the basis for future common-path measurements of atmospheric tip/tilt.

# RESULTS

## Continuous-wave generation of a polychromatic sodium beacon

We generated the polychromatic beacon by resonantly driving sodium with two continuous-wave lasers. A 589-nm laser excited the $3S_{1/2} \rightarrow 3P_{3/2}$ sodium $D_2$ transition. A 569-nm laser drove the subsequent $3P_{3/2} \rightarrow 4D_{5/2}$ transition. Radiative decay from $4D_{5/2}$ produced a cascade containing ultraviolet emission at 330 nm and visible and infrared emissions at other wavelengths (see Fig. 1 for a simplified energy level diagram).

The 589-nm source contained a frequency-shifted repumping component that returned atoms accumulating in the F=1 ground state manifold to the excitation cycle. Both lasers were spectrally narrow compared with the Doppler-broadened absorption line in the mesosphere. A sodium vapor cell spectrometer detected the 330-nm cascade fluorescence and supplied an error signal for the stabilization of the frequency of the 569-nm laser relative to the 589-nm transition.

## Transmitter and receiver

We conducted the on-sky experiment at the Allgäuer Volkssternwarte Ottobeuren in Germany. A schematic of the setup is shown in Fig. 2. The transmitter was installed in a weather-protected container and comprised the two laser systems, beam-conditioning optics, sodium vapor cell frequency reference, and a motorized launch telescope. The measurements reported here used 60 W at 589 nm and 40 W at 569 nm.

The excitation beams were coaligned in position and angle before entering a 203-mm-aperture refractive launch telescope. A two-channel beam-positioning instrument measured the near-field displacement and far-field angle of each beam with resolutions of approximately 10 μm and 5 μrad, respectively. Before the launch telescope, the laser beams had $1/e^2$ diameters of 3 mm and their relative alignment was adjusted to approximately 30 μm in position and 10-15 μrad in angle. Beam expansion in the launch telescope by a factor of ~50 reduced the corresponding angular separation after the launcher to about 0.3 μrad, equivalent to a misalignment of the optical axes of less than 3 cm at an altitude of 90 km.

The overlap was further optimized on sky by geometrically scanning the 589-nm beam around the fixed 569-nm beam and maximizing the sodium return at 569 or 330 nm. The launch telescope expanded the superimposed beams to a ground-level $1/e^2$ diameter of approximately 14 cm. Its focus was adjusted by minimizing the angular width of the 589-nm beacon after the transmitter system had reached thermal equilibrium. A motorized telescope within the 569-nm beam path provided independent control of the 569-nm beam divergence and was used to optimize the relative focus by maximizing the 569- or 330-nm return.

Two coaligned receiving telescopes at approximately 15 m from the launcher were used to measure the photon return flux. A 60-cm f/12 Cassegrain telescope equipped with a monochrome camera and interchangeable narrow-band filters recorded the 589- and 569-nm channels. A 30-cm Newtonian telescope with ultraviolet-enhanced protected-aluminum mirror coatings recorded the 330-nm channel. Its qCMOS camera had a quantum efficiency of 61% at 330 nm. A 390-nm short-pass filter suppressed wavelengths between 560 and 600 nm by a factor of $\sim 10^6$.

## Detection of the ultraviolet beacon

We detected the 330-nm mesospheric beacon on 9 July 2026 (Fig. 3). Images at 589 and 569 nm contained a compact feature at the sodium layer and an extended Rayleigh-scattering plume along the uplink path. Both wavelengths were transmitted from the ground and were therefore scattered throughout the lower atmosphere.

The 330-nm image instead contained a compact feature at the altitude of the sodium layer without a corresponding uplink plume, because no 330-nm radiation was launched from the ground. This morphology identifies the ultraviolet signal as radiation generated through sodium excitation in the mesosphere. Filter leakage from the much brighter 589-nm channel cannot explain the ultraviolet observation. Such leakage would produce an extended Rayleigh plume with the morphology of the launched 589-nm beam.

We further tested the atomic origin of the signals by perturbing the excitation frequencies during consecutive 30-s measurements. Detuning the 569-nm laser from the $3P_{3/2} \rightarrow 4D_{5/2}$ transition made both the compact 569-nm signal and the 330-nm emission vanish, whereas the 589-nm return remained approximately constant. This shows that a potential leakage of the bright 589 nm emission through the spectral filters made no significant contribution to the measured signals at 569 nm and 330 nm. Detuning the 589-nm laser subsequently eliminated all sodium return. The resonant response of the signals distinguishes sodium fluorescence from Rayleigh scattering, which is insensitive to such small frequency detunings.

The spatial confinement of the source to the sodium layer and its correlated dependence on the 569-nm resonance provide independent validation of the 330-nm guide star. To the best of our knowledge, this observation is the first on-sky detection of the 330-nm component of an artificial sodium polychromatic guide star generated by continuous-wave excitation.

## Photon return

After optimization of frequency, beam overlap, focus, repump fraction, and polarization, the typical photon return fluxes at the receiving apertures were $\Phi_{589} \simeq 2 \times 10^7$ photons $m^{-2}s^{-1}$, $\Phi_{569} \simeq 3 \times 10^4$ photons $m^{-2}s^{-1}$, and $\Phi_{330} \simeq 3.5 \times 10^3$ photons $m^{-2}s^{-1}$ (see Fig. 4). The 589-nm return was about $0.7 \times 10^3$ times greater than the 569-nm return and approximately $6 \times 10^3$ times greater than the 330-nm return.

The spread among observing sequences reflects variations in atmospheric transmission, mesospheric sodium abundance, seeing, and residual beam overlap and focus. Because changing laser power also changed thermal lensing in the launch optics, a meaningful power scan would have required readjusting several coupled parameters. We therefore kept total launch power fixed and tested the atomic dynamics by varying the fraction of 589-nm power assigned to repumping (see Fig. 5).

For comparison with theory (see also Fig. 5), the mesospheric sodium column density was constrained using the 589-nm measurements. The effective Gaussian laser beam size at the mesosphere was then constrained independently from the 569-nm return, resulting in a full width at half maximum (FWHM) of about 2.4 m. With these quantities fixed, the 330-nm return flux constitutes a prediction without an additional normalization to the ultraviolet measurements. The observed return fluxes reproduce the repumper dependence, and absolute quantities also agree within factors of order unity at all three wavelengths (Fig. 5). The remaining uncertainty is likely dominated by the atmospheric conditions, such as seeing and transmission at 330 nm, and by residual geometric uncertainties in the laser alignment. The model for pLGS return flux employed here will be published separately (23).

## DISCUSSION

### Projection of tip/tilt control

Having verified our photometric simulation results by on-sky measurements, we can now project the required conditions necessary to reach practically useful tip/tilt control performances. Fig. 6 shows photon-noise-limited per-axis centroiding errors of pLGS and NGS, allowing a comparison between the two as tip/tilt sensing sources. On $x$ and $y$, we show the two independent metrics that determine centroiding performance, i.e. spot sizes of NGS or pLGS on the detector, and return flux, respectively. In case of pLGS, we use the limiting 330-nm flux. In the latter case one also needs to consider the penalty factor $p = \frac{n(\lambda_c)-1}{|n(\lambda_1)-n(\lambda_2)|}$, with $n(\lambda)$ the refractive index of air, since the tilt is measured via the differential tilt for a pLGS (11). For beacon wavelengths $\lambda_1$ and $\lambda_2$, the atmospheric tilt $\theta$ at a correction wavelength $\lambda_c$ is related to the differential centroid displacement $\Delta\theta(\lambda_1, \lambda_2)$ by $\theta = p\ \Delta\theta(\lambda_1, \lambda_2)$. For $\lambda_1$ = 330 nm, $\lambda_2$ = 589 nm, and $\lambda_c$ = 2.1 μm, $p \approx 25.3$. Centroid uncertainties are therefore amplified by approximately a factor of 25 when converted into absolute tilt. The theory for quantification of the resulting tip/tilt precision is outlined in (11) and used in the following. In the performance map Fig. 6, we account for the penalty factor by defining a penalized return flux (turquoise cross), which is the measured 330-nm return flux (turquoise circle) divided by $p^2$. The square arises due to the square root dependence of the tilt error on flux. The penalized return flux then allows a direct comparison with the NGS case.

For the latter, anisoplanatism – that is tip/tilt errors from the NGS being located at an angle from the science target – is a further crucial effect limiting sky coverage. A useful threshold for the centroiding error is 20 mas at 10 ms integration time, where sky coverage with NGS-based tip/tilt sensing starts to drop under typical conditions at 8-10 m class telescopes. If a pLGS reaches this level of performance, realistic estimates show a potential improvement in sky coverage from 16-40% to about 89% (24). The remaining limitation is a consequence of the necessary truth sensing, which we assume to require a $R \leq 19$ NGS within 60″ of the science target. Such an improvement in sky coverage would make many new scientific targets accessible and is expected to lead to widespread adoption at large telescope facilities. For specific studies at high galactic latitudes, already a lower performance may be useful.

Fig. 6 shows the 20-mas threshold (orange line) and our theory predictions for conditions at Paranal observatory (yellow lines). The difference between the measured flux with penalty and the theory shown for 100 W total laser power is mainly a result of the low sodium density during summer in Germany and a reduced UV transmission at low altitude. For the theory extrapolation, we used a typical value for the column density at Paranal observatory ($4 \times 10^{13} \frac{1}{m^2}$). For the experiment at AVSO, we found a factor ~10 lower densities ($4.8 \times 10^{12} \frac{1}{m^2}$). We note that there are multiple linear contributions in modeling the observed flux, which can potentially be interchanged (such as sodium density and atmospheric transmission).

The extrapolation of the expected flux towards angular spot sizes of a few hundred milliarcseconds illustrates that a 20 mas centroiding error may well be within reach based on the pLGS concept demonstrated in this article. The main challenge is reaching sufficiently small spot sizes, which might require uplink pre-compensation of the guide star laser, which was recently demonstrated (25). We have also demonstrated scaling the power of a single laser to 100 W at 589 nm and >140 W using coherent beam combination (26), which can reduce spot-size requirements.

## Next Steps

Another test campaign with common-path chromatic astrometry at a site with excellent seeing would provide a clear answer regarding the feasibility of a significant increase in sky coverage with pLGS-based tip/tilt control at large optical observatories. Laser uplink pre-compensation and laser power scaling are two additional levers to boost pLGS performance in the future. Another goal could be the detection of sodium cascade emission near 2.2 μm (27, 28). This emission provides an additional test of the modeled cascade dynamics and may be enhanced by population inversion and amplified spontaneous emission along the illuminated sodium column. Directional emission would violate the isotropic spontaneous-emission approximation used in the present model and could substantially increase the photon return toward a receiver near the launch axis.

**Acknowledgments:** We thank all the involved members of the Allgäuer Volkssternwarte Ottobeuren e.V. and Lauren Schatz of the US Air Force’s Starfire Optical Range (SOR) for support during the observing campaign, Robert L. Johnson of SOR for providing the qCMOS camera, Eduardo Marin and Antonin Bouchez from Keck Observatory, Andrea di Mira and David Alaluf from ESA, Domenico Bonaccini Calia of Durham University, and Alexander Richter for helpful discussions. Partial funding was provided by ESA through OSIP grant 4000151208/2026/NL/GLC.

**Author contributions:**

Conceptualization: FL, FE, WF

Investigation: MB, CR, SH, ME, AZ, TM, AA, AN, TK, DL, PP, BD, GH

Visualization: CR, DL, MB

Funding acquisition: FL, FE, ME

Project administration: HF

Supervision: FL, FE

Writing – original draft: TO

Writing – review & editing: SR, GB, ME, DL, MB, CR, SS

**Competing interests:** Authors declare that they have no competing interests.

**Data, code, and materials availability:** All data are available in the main text or the supplementary materials.

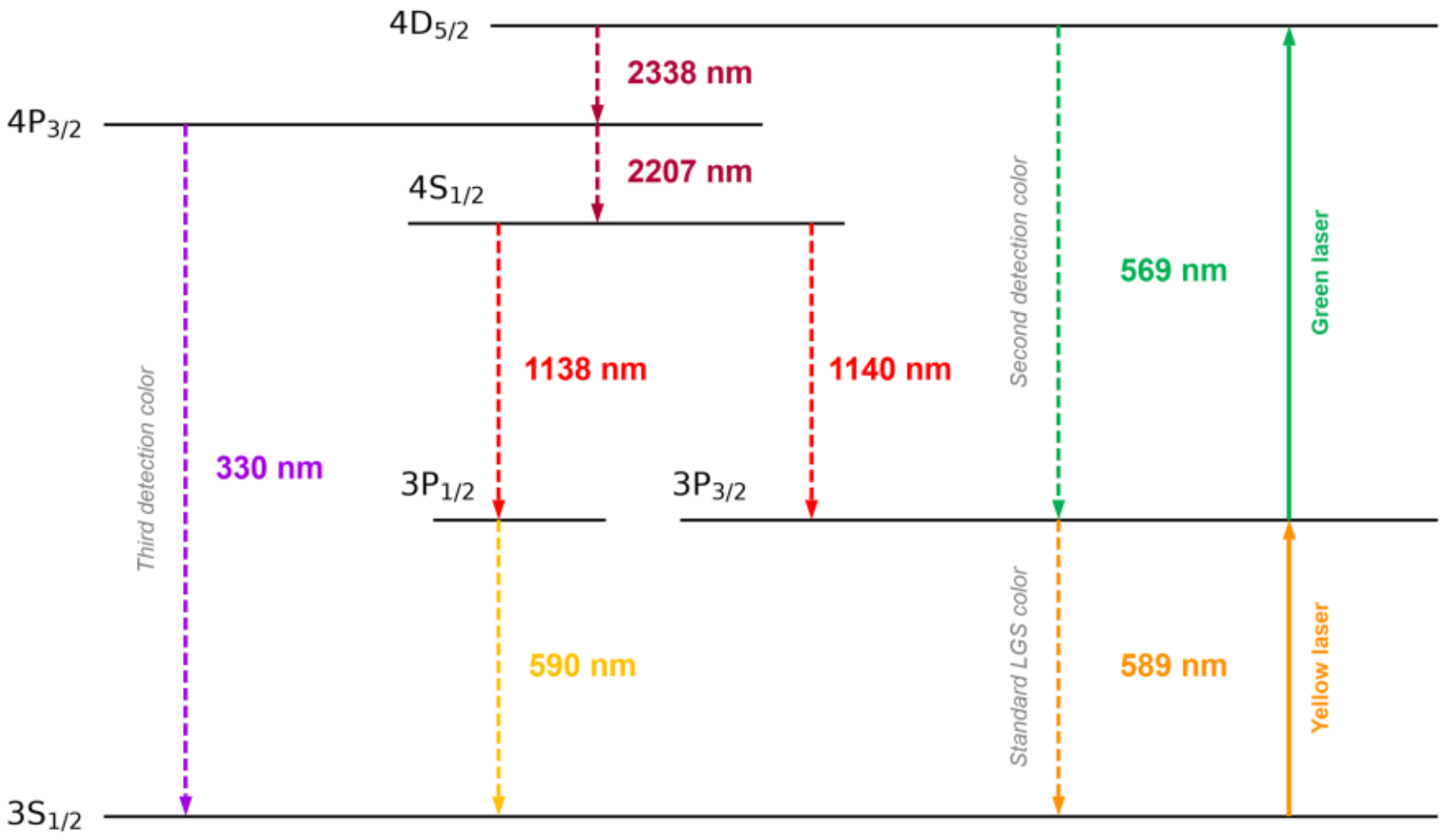

**Fig. 1 Simplified energy level diagram for a polychromatic sodium laser guide star.** High-power lasers at 589 nm and 569 nm are used to excite sodium atoms to the $4D_{5/2}$ state. The subsequent cascaded decay leads to multi-color fluorescence emission, generating a polychromatic laser guide star.

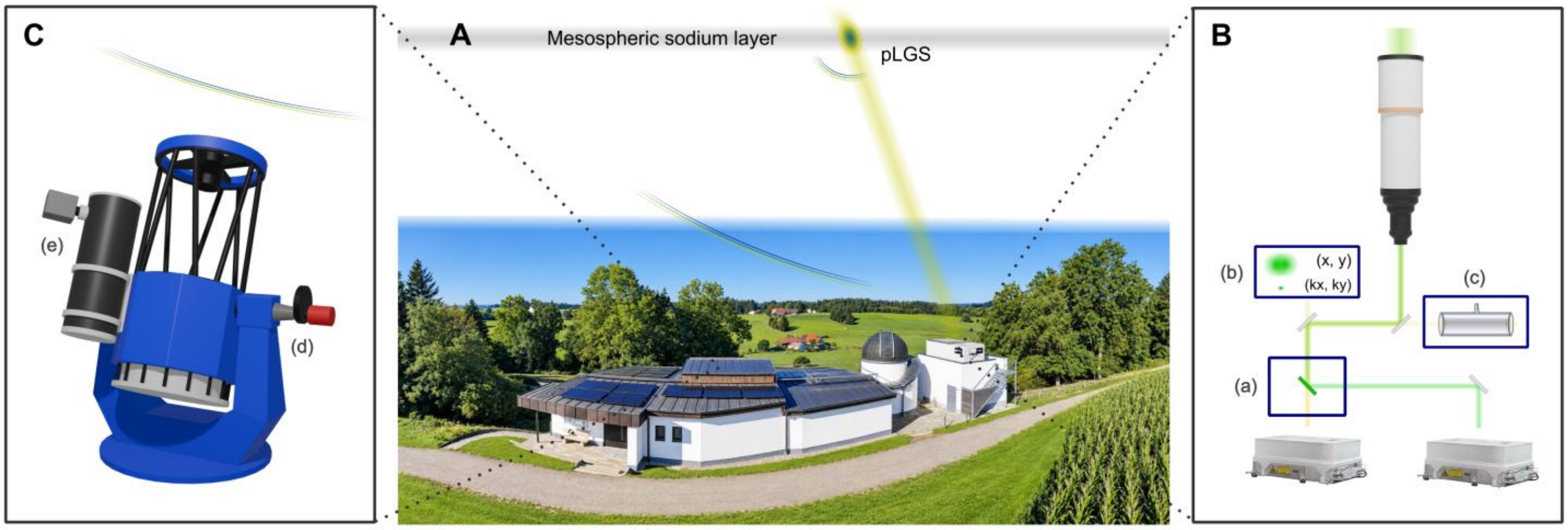

**Fig. 2 Overview of the measurement setup.** A: The light of two continuous-wave lasers at 589 nm (yellow) and 569 nm (green) was launched to the sky to excite sodium atoms in the mesosphere. The fluorescence cascade following two-photon absorption generated a polychromatic laser guide star (pLGS). B: Laser launch setup: The beams of two high-power and narrow-linewidth cw lasers were combined on a dichroic mirror (a) using a beam positioning instrument (b) before they were launched to the sky with a refractive telescope. A sodium vapor cell spectrometer (c) was used to stabilize the frequencies of the lasers. C: Detection telescopes: The yellow and green fluorescence of the pLGS was observed using a 60 cm Cassegrain telescope (d), while a separate, UV-optimized telescope with 30 cm aperture (e) was used to detect the 330 nm fluorescence.

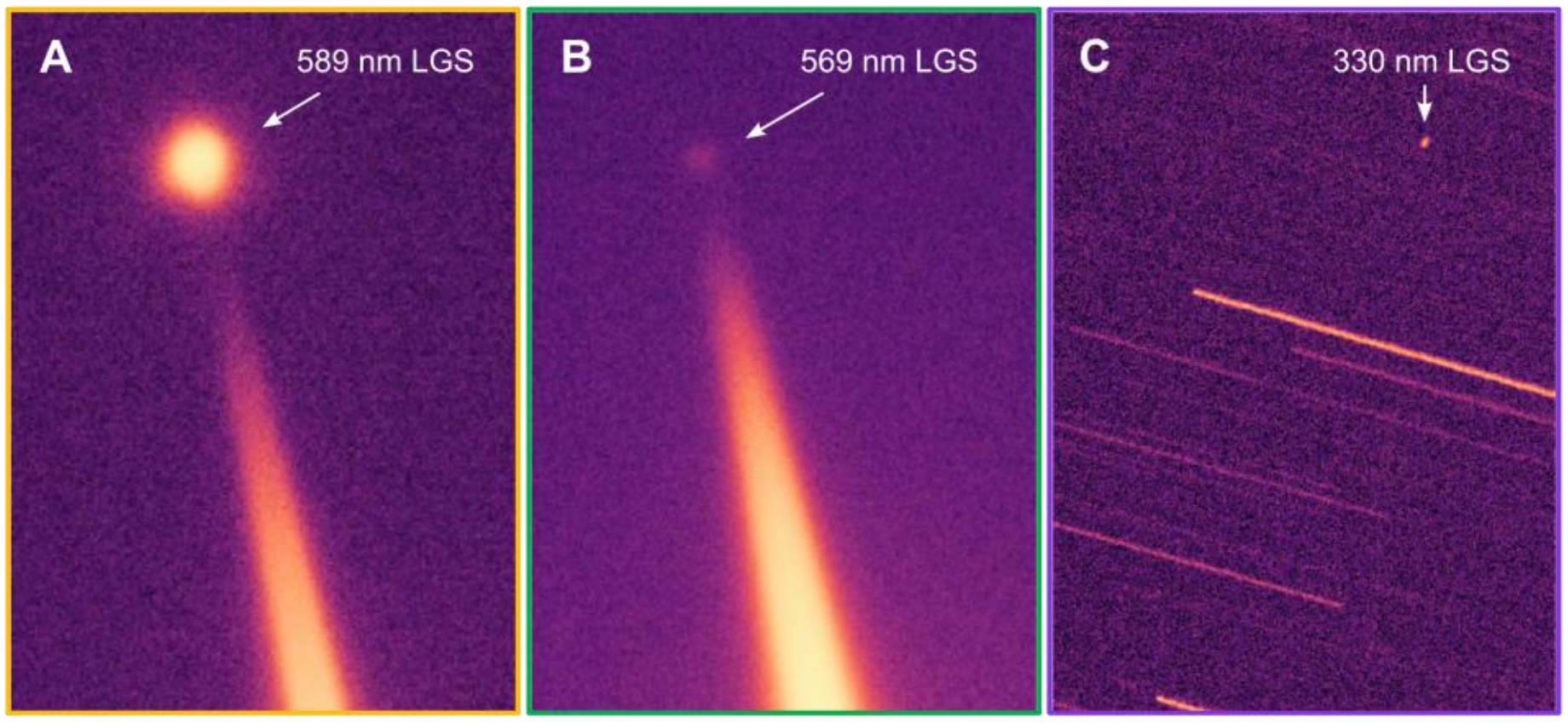

**Fig. 3 Artificial stars at different wavelengths.** First cw observation of the 330 nm component (C) in addition to the components at 589 nm (A) and 569 nm (B). Note that different exposure times were used for the different wavelengths.

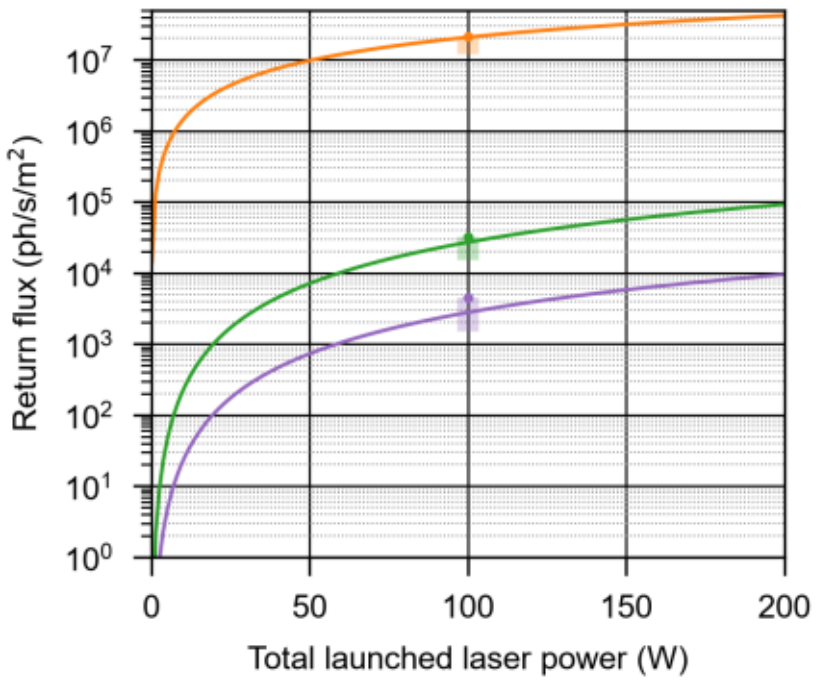

**Fig. 4 Experimentally observed return flux at the different wavelengths.** Dots represent the optimal data set, the bar shows the data range over the whole observation campaign. The theoretical power scaling for a laser spot size of 2.4 m FWHM serves as a guide to the eye, see Fig. 5 for a detailed theory comparison.

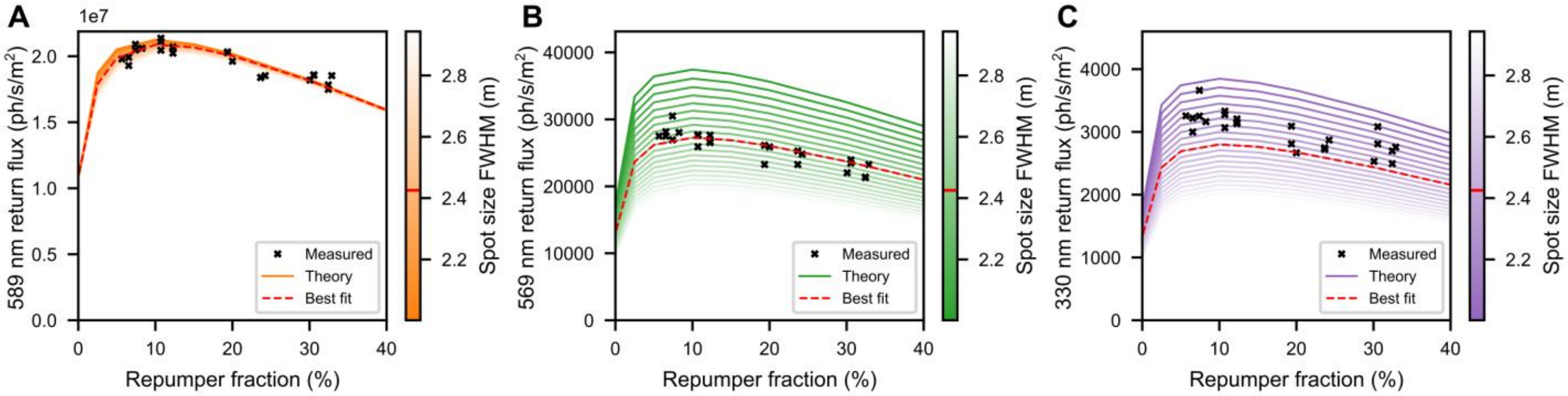

**Fig. 5 Measured return flux at different wavelengths as a function of the repumper fraction and theory comparison.** The theory is shown for different laser spot sizes (see colorbars). The sodium density was fitted to the 589 nm data (A), the spot size in the mesosphere to the 569 nm data (B) to obtain the best fit (red dashed lines). The model predictions for the 330 nm return flux (C) follow without further assumption.

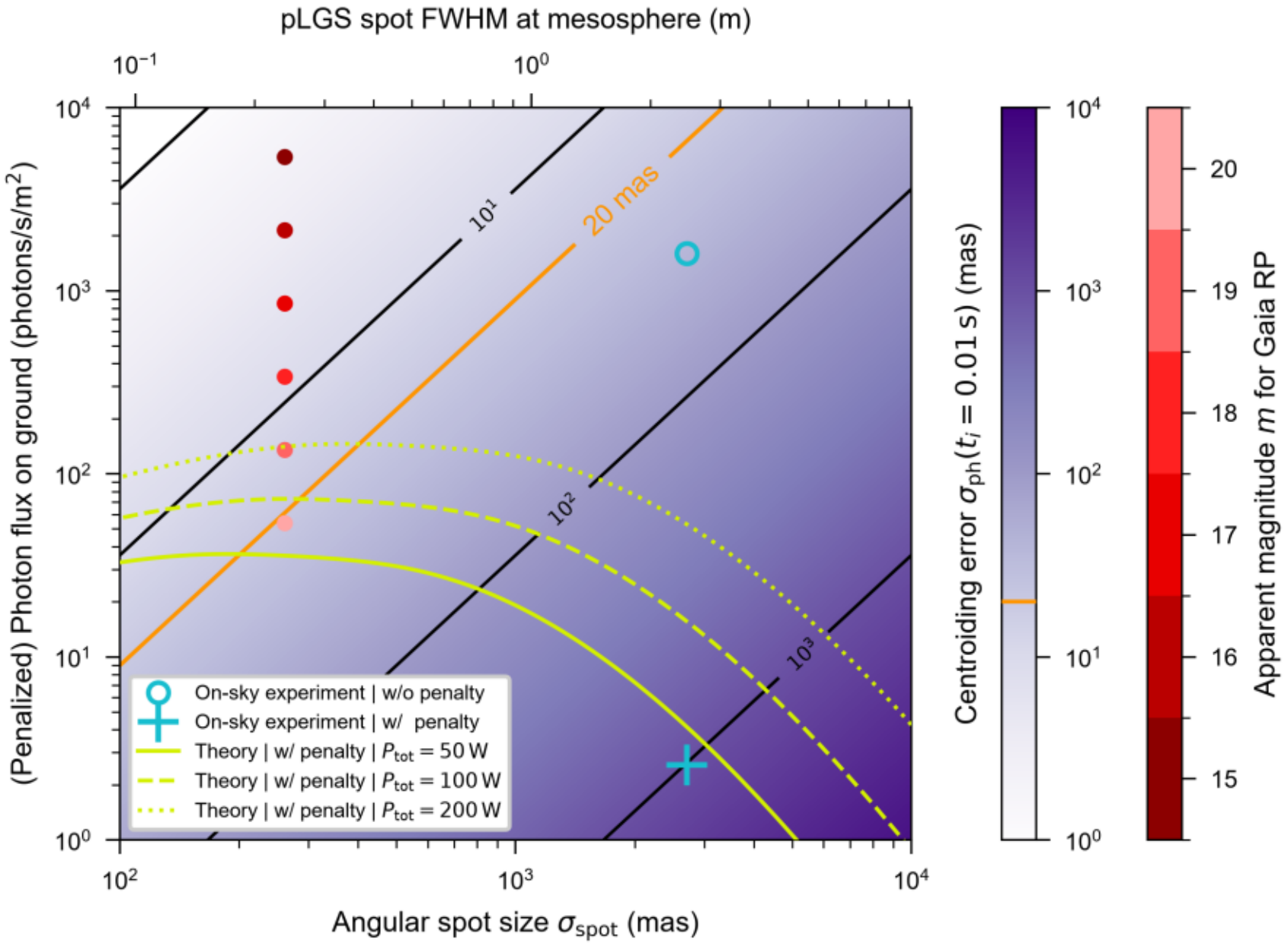

**Fig. 6 Performance map for tip/tilt sensing comparing the demonstrated pLGS to NGS.** The two key parameters of a guide star for tip/tilt sensing are the angular spot size (abscissa) and the photon flux (ordinate). For the pLGS, the relevant flux is divided by a penalty factor of $p^2 = 25^2$ (see text), since the differential tip/tilt is measured. The turquoise markers show the cw pLGS observation reported here (circle: bare flux; cross: with penalty factor). The yellow lines show theory predictions for typical conditions at Paranal observatory. For comparison, seeing-limited NGS are marked on the map for different magnitudes (see red colorbar). The color background and contour lines show the photon-noise-limited centroiding error at an integration time of 10 ms. The orange line at 20 mas is regarded as a threshold for practical pLGS adoption, since sky coverage would significantly increase compared to NGS, which become limited by anisoplanatism at this level for large fractions of the sky.

# SUPPLEMENTARY INFORMATION

## Materials and Methods

### Data acquisition

The return flux from the pLGS was measured using two telescopes. A 60 cm Cassegrain telescope from Astelco was used to image the fluorescence at 569 nm and 589 nm while a 30 cm Newtonian telescope (Skywatcher, Quattro-300P) with a custom recoat for UV detection (protected aluminum) was used to detect the 330 nm fluorescence.

At the output of the telescopes, optical filters were used for selective detection of the fluorescence color of interest. Bandpass filters (Asahi XBPA590 and XBPA570) mounted in an automated filter wheel were used to filter the fluorescence at 569 nm and 589 nm. For UV detection we used a short pass filter (Semrock FF01-390/SP).

Fluorescence at 569 nm and 589 nm was imaged with a camera by ZWO Optical (ASI 183 MM Pro for most of the data shown). The UV fluorescence was imaged with an Orca Quest 2 camera by Hamamatsu.

A custom control software was used for synchronous control of laser parameters and data acquisition. Camera images were saved with the corresponding laser parameters and filter settings in FITS container files.

### Data evaluation

Dark frame subtraction was used as a first step of the analysis, e.g. to mitigate the impact of hot pixels, but had no big impact on the results.

To extract the pLGS signal from a camera image, regions of interest (ROIs) were defined for the signal at the location of the pLGS and close-by for background subtraction. The integrated, background corrected signal in the ROI at the location of the pLGS represented the net pLGS signal. Care was taken to set the background ROIs at positions where the same background was expected as for the signal region (e.g., in case of the 569 nm images, displacement of the background ROI from the signal ROI perpendicular to the Rayleigh plume in order to sample the same Rayleigh background).

The net pLGS signal was converted to number of detected photons using the gain and the quantum efficiency of the camera and taking 12- to 16-bit scale conversion into account where needed.

The photon flux at the telescope aperture was then calculated by dividing the number of detected photons through the transmission of the bandpass filters, the telescope transmission (considering mirror reflectivities and obstruction from the secondary mirror), the telescope aperture and the exposure time of the image.